\documentclass[a4paper,onecolumn,11pt,unpublished]{quantumarticle}
\pdfoutput=1
\usepackage[utf8]{inputenc}
\usepackage[english]{babel}
\usepackage[T1]{fontenc}
\usepackage{amsmath,amssymb,amsthm,mathtools}
\usepackage{booktabs}
\usepackage{pgfplots}
\pgfplotsset{compat=1.17}
\usepackage[numbers]{natbib}
\usepackage[hidelinks]{hyperref}
\AtBeginDocument{\normalfont}

\usepackage{braket}
\newtheorem{theorem}{Theorem}[section]
\newtheorem{proposition}[theorem]{Proposition}
\newtheorem{lemma}[theorem]{Lemma}
\newtheorem{corollary}[theorem]{Corollary}
\theoremstyle{definition}
\newtheorem{definition}[theorem]{Definition}

\newtheorem{example}[theorem]{Example}

\newcommand{\F}{\mathbb{F}}
\newcommand{\Rad}{\operatorname{Rad}}
\newcommand{\St}{\operatorname{Mult}}
\newcommand{\wt}{\operatorname{wt}}
\newcommand{\supp}{\operatorname{supp}}
\newcommand{\Tr}{\operatorname{Tr}}
\newcommand{\Ktau}{K_\tau}
\newcommand{\dZ}{d_Z}
\newcommand{\dX}{d_X}
\newcommand{\CL}{C_{\mathcal L}}
\newcommand{\one}{\mathbf 1}

\begin{document}

\title{A Singleton bound for codes with transversal non-Clifford gates, and a
Tsfasman--Vl\u{a}du\c{t}--Zink construction for large alphabets}
\author{Shiroman Prakash}
\affiliation{Department of Physics and Computer Science, Dayalbagh Educational Institute, Agra 282005, India}
\maketitle

\begin{abstract}
Magic state distillation relies on codes with a transversal non-Clifford gate. How good can such codes
be? For $N$-qudit CSS codes over any field with $Z$-distance $d_Z$ and a transversal diagonal gate of degree $t$, we prove the transversal Singleton bound
$(t-1)\Ktau + t(\dZ-1) \le N + t - 2$, where $\Ktau$ counts the logical qudits that carry magic. For
$t = 3$ this gives $2R + 3\delta_Z \le 1$, half the rate allowed by the quantum Singleton
bound. The bound is tight, and it shows two published distance bounds to be exact. Over $\F_{\ell^2}$, in
every characteristic, algebraic geometry codes achieve $(t-1)R + t\delta_Z \ge 1 - 2(t-1)/(\ell-1)$, a
Tsfasman--Vl\u{a}du\c{t}--Zink-type counterpart.
\end{abstract}
\tableofcontents

\section{Introduction}\label{sec:intro}

Fault-tolerant quantum computers need a non-Clifford gate, and no quantum code has a universal set of
transversal gates \cite{EastinKnill}. Magic state distillation supplies the missing gate, with a Clifford
circuit that turns many noisy copies of a magic state into fewer, cleaner ones
\cite{BravyiKitaev,BravyiHaah}. In its standard form it uses a code on which a non-Clifford gate is
\emph{transversal}, implemented by the same single-qudit gate on every physical qudit. A code with $N$
physical qudits, $K$ logical qudits and $Z$-distance $\dZ$ turns $N$ magic states with error
$\varepsilon$ into $K$ magic states with error $O(\varepsilon^{\dZ})$ \cite{BravyiHaah}. The asymptotic cost was long summarized
by the exponent $\gamma = \log(N/K)/\log\dZ$, which was brought below $1$ and towards $0$
\cite{HastingsHaah,KrishnaTillich}.

In the last few years, families with rate $K/N$ and relative distance $\dZ/N$ both bounded away from
zero have been constructed over a large alphabet \cite{WHY}; over every fixed prime-power alphabet, for
$CCZ$ across three code blocks, and, for alphabets of size at least $5$, also for a single-qudit
cubic phase gate \cite{GolowichGuruswami}; over qubits \cite{Nguyen,SanJose}; and explicitly over $\F_{64}$
\cite{Cervia}. For all of them $\gamma \to 0$, and with a decoding step they give constant-overhead
distillation \cite{WHY,SanJose}. The exponent therefore no longer separates these constructions. The quantities of interest are now $K/N$, the number of magic states produced per input, and
$\dZ/N$, which governs the error suppression per input. \emph{Which pairs of rate $K/N$ and relative distance $\dZ/N$ are
possible, and over which alphabets?}

For classical codes this question is framed by upper and lower bounds. The \emph{Singleton bound}
$d \le n - k + 1$ \cite{Singleton} gives $R + \delta \le 1$ over every alphabet. Reed--Solomon codes
\cite{ReedSolomon} meet it, but only when the alphabet is at least as large as the length. Over a fixed
alphabet the Singleton bound is an upper bound that cannot be reached. Two lower bounds exist. The Gilbert--Varshamov bound
\cite{Gilbert,Varshamov} guarantees good codes non-constructively, and Tsfasman, Vl\u{a}du\c{t} and Zink
(TVZ) \cite{TVZ} showed that algebraic geometry codes \cite{Goppa} on curves with many rational points
\cite{Ihara,TVZ} achieve
\[
  R + \delta \ge 1 - \frac{1}{\sqrt q - 1} \qquad (q \text{ a square}),
\]
which beats Gilbert--Varshamov on an interval of rates for $q \ge 49$. The Singleton and TVZ bounds are parallel lines
in the $(\delta, R)$ plane, with a gap $1/(\sqrt q - 1)$ that shrinks as the alphabet grows. For quantum codes the alphabet size is the dimension of the physical qudits, or, for a code that is
mapped to qubits or qutrits, it sets the cost of that mapping.

The quantum Singleton bound $K + 2(d - 1) \le N$ \cite{KnillLaflamme} does not take a transversal non-Clifford gate into account.
The existence of such a transversal gate is a strong constraint, and one expects a loss in rate and distance that neither the classical nor quantum Singleton
bound can quantify. Here we provide analogues of both the Singleton bound and the TVZ bound for codes
with a transversal non-Clifford gate. 

A transversal diagonal gate of degree $t$, such as $T$ or the qudit cubic phase gate \cite{HowardVala}
for $t = 3$, or $CCZ$ across three code blocks, multiplies each basis state $|j\rangle$ by a phase whose exponent is
a polynomial of degree $t$ in $j$. The degree corresponds to the level in the Clifford hierarchy
\cite{GottesmanChuang,CuiGottesmanKrishna}. When $t$ is smaller than the characteristic, such a gate lies
in the $t$-th level of the hierarchy. It preserves a CSS code exactly when adding an $X$-stabilizer never
changes this phase. We call this algebraic condition the \emph{gate condition} $(G_t)$. It says that the
coordinatewise product of $t$ code words of $X$-type, at least one of which is a stabilizer, sums to zero,
possibly with weights (Section~\ref{sec:gates}). For qubits and $t = 3$ it is the triple-overlap part of
triorthogonality \cite{BravyiHaah}. Products of codes have large dimension, so this orthogonality
condition limits both the number of logical qudits and the distance.

The gate need not act on every logical qudit. In a suitable logical basis the logical gate may act as the
identity on some of the logical qudits, and we say that those carry no magic. We write $\Ktau \le K$ for the number of logical
qudits on which it acts nontrivially. This is the number of distilled magic states.

Our first result (Theorem~\ref{thm:bound}) is a Singleton bound for these codes, over every field, which
we call the \emph{transversal Singleton bound}:
\[
  (t-1)\Ktau + t(\dZ - 1) \le N + t - 2 .
\]
For $t = 2$ it takes the form of the quantum Singleton bound. For $t = 3$ it gives
$2R + 3\delta_Z \le 1$ for families, so compared with the quantum Singleton bound $R + 2\delta \le 1$ the
maximal rate drops from $1$ to $1/2$ and the maximal relative distance from $1/2$ to $1/3$. For qubit
triorthogonal codes, whose logical form is diagonal, it gives $N \ge 2K + 2$ whenever $\dZ \ge 2$,
sharpening a bound of Nezami and Haah \cite{NezamiHaah}.

The idea of the proof is visible in Reed--Solomon codes. Let the stabilizers be the
evaluations on all of $\F_q$ of the polynomials of degree at most $a$, and the code words of $X$-type
those of degree at most $b$. A product of one stabilizer and $t - 1$ code words is a polynomial of degree
at most $a + (t-1)b$, and the gate condition asks that its values sum to zero. Over $\F_q$ this holds
whenever the degree is at most $q - 2$. In this degree count the stabilizer degree $a$ appears $t$
times, once directly and once inside each of the other $t-1$ factors, while the $b - a$ degrees that
carry logical qudits appear $t - 1$ times. Since the stabilizer degree also determines the $Z$-distance,
the degree count is the bound. For general codes the same count holds with dimensions in place of
degrees. A Singleton argument gives an undetected logical $Z$-error of weight at most one more than the
dimension of the stabilizer space. The gate condition makes the stabilizer space orthogonal to all
products of $t-1$ code words. Crucially, a theorem of Mirandola and Z\'emor \cite{MZ} shows that these products
span a space whose dimension grows like $t-1$ times the dimension of the code, just as degrees add
under multiplication, unless the code decomposes into pieces on disjoint coordinates. Given this theorem the
proof is short. Logical qudits on which the gate acts trivially can be counted as stabilizers, which is
why the bound involves $\Ktau$.

The bound is tight. Reed--Solomon codes evaluated on all of $\F_q$, punctured or not, meet it for every
$t$ (Propositions~\ref{prop:rs} and~\ref{prop:prs}), and so do the $[[8,3,2]]$ code
\cite{CampbellSmallest} and two codes of Cervia et al.\ \cite{Cervia}, whose stated distance lower bounds
it shows to be exact (Corollary~\ref{cor:cervia}).

Our second result is the TVZ counterpart. We follow Tsfasman, Vl\u{a}du\c{t}
and Zink and replace Reed--Solomon codes (polynomials on the line) by functions on a curve, with the order of the poles in
place of the degree. On the line, the gate condition comes from the vanishing of sums of polynomial
values over $\F_q$. On a curve of genus $g$ its replacement is the residue theorem, which makes weighted
sums of function values vanish up to a degree that is larger by $2g$, with fixed nonzero weights on the
coordinates. The genus therefore enters twice, with opposite signs. The products of $t$ functions may
have degree larger by $2g$, but the guaranteed $Z$-distance is smaller by $2g$, and it is counted $t$
times. Each unit of genus thus lowers the attainable value of $(t-1)K + t(\dZ - 1)$ by $2(t-1)$
(Theorem~\ref{thm:ag}). The Garcia--Stichtenoth tower \cite{GS96} supplies curves with many rational
points per unit of genus, together with a differential whose residues make all the weights equal to $1$.
Over $\F_{\ell^2}$, for every prime power $\ell > 2t - 1$, this gives (Theorem~\ref{thm:tower})
\[
  (t-1)R + t\delta_Z \ge 1 - \frac{2(t-1)}{\ell - 1} .
\]
For $t = 3$ the right-hand side is $1/3$ at $q = 49$, $3/7$ at $q = 64$ and $1/2$ at $q = 81$. This
line is parallel to the transversal Singleton bound $(t-1)R + t\delta_Z \le 1$, just as the TVZ bound is parallel to the
Singleton bound, with the gap widened from $1/(\ell-1)$ to $2(t-1)/(\ell-1)$.

This result is new in two respects. First, the codes of Golowich and Guruswami \cite{GolowichGuruswami}
already support a transversal cubic phase gate over these alphabets, but their dimension and distance
are given only up to constant factors; Theorem~\ref{thm:tower} gives an explicit trade-off between rate and
distance, at a known distance from the transversal Singleton bound. Second, explicit constructions on the
Garcia--Stichtenoth tower had been given only in characteristic $2$ \cite{Nguyen,Cervia,SanJose}. Ours
works in every characteristic, because the differential $dz/(z-1)$ makes all the weights equal to $1$.
Most of the algebraic input is in \cite{StichtenothTransitive}, and Appendix~\ref{app:tower} derives the
one identity that we did not find in the literature for odd characteristic. The companion paper
\cite{PaperII} treats the smallest odd alphabet, $\F_3$. It combines these codes over $\F_{81}$ with a
map $\F_{81} \to \F_3^9$ that writes the trilinear form $\Tr(abc)$ as a sum of cubes, obtaining
asymptotically good qutrit codes with a transversal non-Clifford gate and distillation of magic states
with constant overhead.

\paragraph{Related work.} A related earlier bound is due to Berardini, Caminata and Ravagnani
\cite[Thm.~3.9]{BCR}. For CSS-T codes, with $C_1 = H$ and $C_2 = W_0$ in our notation, they prove
$2K + 3(d - 1) \le N + 1$ with $d = \min(d_1, d_2^\perp)$, where $d_1$ and $d_2^\perp$ are the minimum
distances of $H$ and $W_0^\perp$, assuming that $W_0$ contains a word of weight $N - d_1$.
Theorem~\ref{thm:bound} needs no such assumption, uses $\dZ \ge d_2^\perp$ and $\Ktau$ in place of $d$
and $K$, and holds for every $t$ and every field. Their bound with $K$ is consistent with
Example~\ref{rem:degenerate}, where $d_1 = 2$. Very recently, Wu, Lin and Cheng \cite{WuLinCheng} 
gave an upper bound on rate and distance for qubit codes whose transversal phase gates can be addressed
to chosen logical qubits, a different setting from Theorem~\ref{thm:bound}; codes with such gates are constructed in
\cite{HVWZ25a,HVWZ25b,LinWuCheng,Meiburg}. Golowich and Guruswami \cite{GolowichGuruswamiFOCS} add checks
of sublinear weight to the constructions above, with nearly good parameters or a growing alphabet.
Codes preserved by transversal $T$ (CSS-T codes) have been studied as a problem in classical coding
theory \cite{RengaswamyClassical,Rengaswamy,CampsMorenoCSST,CampsMorenoTri,JaramilloVelez};
asymptotically good CSS-T codes exist, but their logical gate may be trivial or Clifford
\cite{Berardini,ReddyKashyap}, which is the situation $K_\tau = 0$ of Section~\ref{sec:gates}.
Triorthogonal codes of finite length have been constructed, classified and decoded in
\cite{HaahHastings,NezamiHaah,CampsMorenoTri,JainAlbert,Baldelli,WillsJainSingh}. For qudits of odd prime
dimension, distillation with codes of finite length goes back to
\cite{AnwarCampbellBrowne,CampbellAnwarBrowne}; see
\cite{CampbellEnhanced,KrishnaTillich,PrakashSaha,SahaPrakash,PrakashCyclic,PrakashRamya,PrakashSM,PrakashGupta}
for later work and \cite{DawkinsHoward,PrakashGolay} for protocols that distill other magic states. The
product Singleton bound of Randriambololona \cite{Randriam13} and its equality cases \cite{MZ} concern the
minimum distance of a product code; Theorem~\ref{thm:bound} uses instead a dimension inequality of
Mirandola and Z\'emor \cite{MZ}.

\paragraph{Scope and organization.} All statements concern the $Z$-distance, which is the distance
relevant to distillation with a diagonal gate. Beyond the first level of the tower,
Theorem~\ref{thm:tower} is an existence statement.
Section~\ref{sec:gates} sets up CSS codes, the condition $(G_t)$ and the gates. After
Section~\ref{sec:gates} the quantum setting enters only through the subspaces $W_0 \subseteq H$, the
weights $w$ and condition $(G_t)$, and the remaining arguments are classical coding theory.
Section~\ref{sec:bound} proves the bound and Section~\ref{sec:tight} gives codes that meet it.
Section~\ref{sec:ag} recalls algebraic geometry codes and constructs codes on the tower, and
Section~\ref{sec:conclusion} discusses open problems. The appendices prove
Proposition~\ref{prop:gates} and the divisor identity on the tower.

\section{CSS codes and the condition \texorpdfstring{$(G_t)$}{(Gt)}}\label{sec:gates}

\subsection{Notation}\label{sec:css}

Let $\F = \F_q$ with $q = p^r$ and $p$ prime. For $x \in \F^n$ let $\wt(x) = |\supp x|$ be its Hamming
weight, and let $x \cdot y = \sum_l x_ly_l$. A linear code $C \subseteq \F^n$ of dimension $k$ and
minimum distance $d$ is written $[n,k,d]_q$, and $C^\perp = \{x : x\cdot c = 0 \text{ for all } c \in C\}$ is
its dual. Transversal diagonal gates multiply code words coordinate by coordinate, so the relevant
operation is the \emph{componentwise} (Schur) product \cite{Randriambololona,Couvreur21}
\[
  x * y = (x_1y_1, \dots, x_ny_n), \qquad S * T = \operatorname{span}\{x * y : x \in S,\ y \in T\},
\]
with powers $S^{*j} = S * \dots * S$. Note that $x \cdot (y * z) = \sum_l x_ly_lz_l$ is symmetric in
$x, y, z$.

Let $\omega = e^{2\pi i/p}$ and $\Tr : \F_q \to \F_p$ the trace. A qudit of dimension $q$ has basis
$|j\rangle$, $j \in \F_q$, and Pauli operators $X(a)|j\rangle = |j + a\rangle$,
$Z(b)|j\rangle = \omega^{\Tr(bj)}|j\rangle$, extended to $N$ qudits coordinatewise \cite{Gottesman1999,Ketkar}.
For linear $W_0 \subseteq H \subseteq \F_q^N$, the CSS code $(H, W_0)$ \cite{CalderbankShor,Steane} is
spanned by the coset states
\[
  |c + W_0\rangle = |W_0|^{-1/2}\textstyle\sum_{a \in W_0}|c + a\rangle, \qquad c \in H ,
\]
and encodes $K = \dim H - \dim W_0$ qudits, labeled by $H/W_0$. Its stabilizers are $X(a)$, $a \in W_0$,
and $Z(v)$, $v \in H^\perp$. A $Z$-type error $Z(v)$ is undetected when $v \perp W_0$ and is
harmful when $v \notin H^\perp$, so the $Z$-distance is
\[
  \dZ = \min\{\wt(v) : v \perp W_0,\ v \not\perp H\}.
\]
Distillation with a diagonal gate only faces $Z$-type errors, so $\dZ$ is the relevant distance, and we
write $[[N, K, \dZ]]_q$. The $X$-distance $\dX = \min\{\wt(h) : h \in H \setminus W_0\}$ does not enter
either bound of this paper, and we do not use it.

\subsection{Transversal gates}\label{sec:transversal}

A transversal diagonal gate multiplies each basis state $|c\rangle$, $c \in \F_q^N$, by a phase. Coset
states of different cosets have disjoint supports, so such a gate preserves the code space of
$(H, W_0)$ exactly when its phase is constant on every coset $c + W_0$ with $c \in H$, and it then acts on
the code space through the values of the phase on $H/W_0$.

The basic example is, for $w \in (\F_q^\times)^N$, the \emph{transversal gate of degree $t$}
\[
  U_{t,w} = \bigotimes_{l=1}^N \sum_{j \in \F_q} \omega^{\Tr(w_l j^t)}\,|j\rangle\langle j|,
  \qquad U_{t,w}|c\rangle = \omega^{\Tr F(c)}|c\rangle, \quad F(c) = \sum_l w_l c_l^t .
\]
For $t = 3$ and $p \ge 5$ this is the transversal cubic phase gate, the usual qudit analogue of
$T$.\footnote{In the notation of \cite[Defs.~2.8, 2.9]{GolowichGuruswami}, $U_{3,w} = \bigotimes_l U_q^{w_l}$.
For $q = p$ it is $\bigotimes_l U^{w_l}$, with $U = \sum_j \omega^{j^3}|j\rangle\langle j|$ the gate of
\cite{PrakashCyclic}.} Its phase is constant on cosets when $F(c + a) = F(c)$ for $c \in H$ and $a \in W_0$.
By the binomial expansion,
\begin{equation}\label{eq:Fexpand}
  F(c + a) - F(c) = \sum_{k=1}^t \binom tk \sum_l w_l\, c_l^{t-k} a_l^k ,
\end{equation}
and every term on the right is a weighted sum of products of $t$ code words, at least one of which is the
stabilizer $a$. This leads to the following condition.

\begin{definition}\label{def:G}
Let $W_0 \subseteq H \subseteq \F^N$ be linear, $w \in (\F^\times)^N$ and $t \ge 2$, and put
\[
  \tau_w(a, b^{(2)}, \dots, b^{(t)}) = \sum_{l=1}^N w_l\, a_l\, b^{(2)}_l \cdots b^{(t)}_l .
\]
The triple $(H, W_0, w)$ satisfies $(G_t)$ if $\tau_w$ vanishes whenever its first argument lies in $W_0$
and the others lie in $H$, that is, if $w * W_0 \perp H^{*(t-1)}$. We write $\tau = \tau_{\one}$, and set
\begin{gather*}
  \Rad = \{a \in H : \tau_w(a, b^{(2)}, \dots, b^{(t)}) = 0 \text{ for all } b^{(i)} \in H\}
        = \{a \in H : w * a \perp H^{*(t-1)}\}, \\
  K = \dim H - \dim W_0, \qquad \Ktau = \dim H - \dim \Rad .
\end{gather*}
\end{definition}

With unit weights $w = \one$, condition $(G_t)$ says that every product of $t$ code words of $H$ sums to
zero as soon as one of them is a stabilizer; general weights allow the gate to differ from qudit to
qudit. The form $\tau_w$ is symmetric and $t$-linear on $H$. By $(G_t)$ it vanishes as soon as one argument
lies in $W_0$, so its value depends only on the cosets of its arguments modulo $W_0$, that is, on their
logical parts. It therefore defines a symmetric $t$-linear form $\bar\tau$ on $H/W_0 \cong \F^K$, the
\emph{logical form}. The logical form need not involve all $K$ logical qudits. Its radical is $\Rad/W_0$,
and $\Ktau$ is the number of logical qudits it depends on after a change of logical basis, so $\Ktau = K$
exactly when $\bar\tau$ is nondegenerate.

\begin{proposition}[Gates of degree $t$, $p > t$]\label{prop:gates}
Let $p > t \ge 2$ and let $W_0 \subseteq H \subseteq \F_q^N$ be $\F_q$-linear.
\begin{enumerate}
\item[\textup{(i)}] If $(H, W_0, w)$ satisfies $(G_t)$, then $F(c + a) = F(c)$ for all $c \in H$,
$a \in W_0$. Hence $U_{t,w}$ preserves the code space, with no correction, and acts on it as
$|c + W_0\rangle \mapsto \omega^{\Tr\bar F(c + W_0)}|c + W_0\rangle$, where $\bar F$ is the function
induced by $F$ on $H/W_0$.
\item[\textup{(ii)}] Conversely, if $Z(z)U_{t,w}$ preserves the code space for some $z \in \F_q^N$, then
$(H, W_0, w)$ satisfies $(G_t)$.
\item[\textup{(iii)}] In the situation of \textup{(i)}, write $H/W_0 = R \oplus S$ with
$R = \Rad/W_0$ and $\dim S = \Ktau$. In the corresponding logical tensor product decomposition, the
logical gate is the identity on the $K - \Ktau$ qudits of $R$ times a diagonal gate $D_S$ on the
$\Ktau$ qudits of $S$, and $D_S$ lies in the $t$-th level of the Clifford hierarchy
\cite{GottesmanChuang,CuiGottesmanKrishna}. For $t = 3$, $D_S\bar X(s)D_S^\dagger$ is not a Pauli
operator for any nonzero $s \in S$; in particular, the logical gate is a Clifford operator if and only if
$\Ktau = 0$.
\end{enumerate}
\end{proposition}

The proof is in Appendix~\ref{app:gates}. Part (i) is \eqref{eq:Fexpand} together with $(G_t)$. Part (ii) is an
elementary converse, obtained by rescaling $c$ (which requires $t < p$); for the cubic gate with
$p \ge 5$ it is also discussed in \cite{SahaNotes}. We include it, and the converses below, only so that
the transversal Singleton bound applies to every code with the gate. Part (iii) says that $\Ktau$ counts
the logical qudits on which the logical gate acts; the others
carry no magic.\footnote{This relates to a result of Guzm\'an-Vega, Jim\'enez-Cervantes and Sarmiento-Rosales
\cite{GJS}, who show that for $p \ge 5$ passing orthogonality tests does not guarantee a non-Clifford
logical gate. For codes satisfying $(G_3)$, part (iii) identifies $\Ktau \ge 1$ as the condition required for the gate.}

\subsection{Other gates}\label{sec:othergates}

The same condition governs the other transversal gates used for distillation.

\emph{Gates across $t$ blocks.} The gate
\[
  |x_1,\dots,x_t\rangle \mapsto \omega^{\Tr(x_1\cdots x_t)}|x_1,\dots,x_t\rangle,
\]
applied transversally to $t$ blocks of the same code, multiplies
$|b^{(1)} + W_0\rangle \otimes \cdots \otimes |b^{(t)} + W_0\rangle$ by $\omega^{\Tr\tau(b^{(1)},\dots,b^{(t)})}$.
By $(G_t)$ with unit weights and the symmetry of $\tau$, this phase is unchanged when any argument moves
within its coset of $W_0$, so the gate preserves the code space and acts as $\omega^{\Tr\bar\tau}$, in every
characteristic. Conversely, if the gate followed by $Z$-type corrections $Z(z_1) \otimes \cdots \otimes Z(z_t)$ preserves
the code space, then $\Tr\tau(a, b^{(2)}, \dots, b^{(t)}) + \Tr(z_1 \cdot a) = 0$ for $a \in W_0$ and
$b^{(i)} \in H$, and replacing $b^{(2)}$ by $\mu b^{(2)}$, $\mu \in \F_q$, gives $(G_t)$. For $t = 3$ and $p = 2$ this is the $CCZ$-type gate of \cite{Cervia}.

\emph{Qutrits.} When $p \le t$ the gate $U_{t,w}$ becomes degenerate. For $p = t = 3$, every $w_l$ is a cube
$v_l^3$ and $\Tr(w_lj^3) = \Tr(v_lj)$, so $U_{3,w}$ is a Pauli operator. The relevant non-Clifford qutrit gate is
instead $U = \operatorname{diag}(1, \zeta, \zeta^{-1})$, $\zeta = e^{2\pi i/9}$
\cite{HowardVala,PrakashCliffordT,PrakashCyclic}. It acts as $U|j\rangle = \zeta^{\iota(j)}|j\rangle$ with
$\iota : \F_3 \to \{-1, 0, 1\}$ the balanced lift, so $U^{\otimes N}|c\rangle = \zeta^{f(c)}|c\rangle$ with
$f(c) = \sum_l \iota(c_l)$. Checking the nine pairs $x, y \in \F_3$ gives
$\iota(x + y) \equiv \iota(x) + \iota(y) + 3\iota(x^2y + xy^2) \pmod 9$, so
$f(c + a) = f(c) + f(a) + 3(\tau(c,c,a) + \tau(c,a,a))$ in $\mathbb Z/9$. The companion paper
\cite{PaperII} shows that $(G_3)$ suffices for $U^{\otimes N}$ to preserve the code space up to a Pauli
correction, with the same role for $\Ktau$. Conversely, if $Z(z)U^{\otimes N}$ preserves the code space,
then $c = 0$ gives $f(a) = -3z\cdot a$, hence $\tau(c,c,a) + \tau(c,a,a) = 0$ for $c \in H$, $a \in W_0$;
replacing $a$ by $-a$ gives $\tau(c,c,a) = 0$, and polarizing in $c$ gives $(G_3)$.

\emph{Qubits.} Transversal $T$ followed by a diagonal Clifford correction multiplies $|c\rangle$,
$c \in \F_2^N$, by $e^{i\pi\phi(c)/4}$ with $\phi(c) = \wt(c) + 2Q(c)$, where $Q$ is the
$\mathbb Z/4$-valued quadratic form of the $S$, $CZ$ and $Z$ gates. If it preserves the code space,
$\phi(c + a) \equiv \phi(c) \pmod 8$ for $c \in H$, $a \in W_0$, and
$\wt(c + a) = \wt(c) + \wt(a) - 2|c \wedge a|$ gives $|c \wedge a| \equiv 2L_a(c) \pmod 4$ with
$L_a$ linear modulo $2$. Comparing $c = b$, $b'$ and $b + b'$ shows that $|a \wedge b \wedge b'|$ is
even, which is $(G_3)$. We do not treat non-diagonal corrections. Rengaswamy et al.\ characterize the
codes preserved exactly by transversal $T$ \cite[Thm.~2, Cor.~7]{Rengaswamy}, and triorthogonal codes
\cite{BravyiHaah} are the most general CSS family of this kind that realizes logical transversal $T$
\cite[Cor.~15]{Rengaswamy}. For a triorthogonal matrix in the sense of \cite{BravyiHaah}, let $W_0$ be spanned by its rows of
even weight and $H$ by all its rows. All pair and triple overlaps of rows are even and the logical rows
have odd weight, so $(G_3)$ holds and the logical form is diagonal with nonzero entries, that is,
$\Ktau = K$.

In each of these settings a code with the transversal gate satisfies $(G_t)$, and from now on we work
with $(G_t)$ alone. Two examples show the extremes of $\Ktau$.

\begin{example}[All logical qudits carry magic]\label{ex:832}
For the $[[8,3,2]]$ code \cite{CampbellSmallest}, $H$ is the Reed--Muller code $RM(1,3)$, spanned by $\one$ and the three
coordinate functions $h_1, h_2, h_3$ on $\F_2^3$, and $W_0$ is spanned by $\one$. The triple overlap
$\tau(h_1,h_2,h_3)$ is odd, and every other triple overlap of logical rows is even, so the logical form
is $\bar\tau(x,y,z) = \sum_{\sigma} x_{\sigma(1)}y_{\sigma(2)}z_{\sigma(3)} \bmod 2$, the sum over the six
permutations of $\{1,2,3\}$, which is the form of $CCZ$. No nonzero logical vector lies in the
radical, so $\Ktau = K = 3$.
\end{example}

\begin{example}[No logical qudit carries magic]\label{rem:degenerate}
Let $p$ be odd and let $H \subseteq \F_p^{2m}$ consist of the vectors $(x_1,-x_1,\dots,x_m,-x_m)$, with
unit weights. The form $\tau$ vanishes identically on $H$, since the two coordinates of each pair
contribute $x^3 + (-x)^3 = 0$. So $(G_3)$ holds for every $W_0 \subseteq H$, $\Rad = H$, and $\Ktau = 0$
however large $K$ is. The transversal gate acts as the identity. Take for $W_0$ the image of an MDS code
$C \subseteq \F_p^m$ of dimension $r$ under $x \mapsto (x_1, -x_1, \dots, x_m, -x_m)$ (for instance a
Reed--Solomon code, which exists for $m \le p + 1$). This gives $K = m - r$, $\dZ = r+1$ and $2K + 3(\dZ-1) = N + r$, which exceeds $N + 1$ for $r \ge 2$. So a
bound of Singleton type cannot hold for $K$; it has to be stated for $\Ktau$, which counts only the logical
qudits that carry magic.
\end{example}

\section{The transversal Singleton bound}\label{sec:bound}

The proof is the degree count of the introduction with dimensions in place of
degrees. The Singleton step (Lemma~\ref{lem:singleton}) bounds $\dZ - 1$ by $\dim\Rad$, the definition of
$\Rad$ places $w * \Rad$ inside $(H^{*(t-1)})^\perp$, and Lemma~\ref{lem:powers} bounds
$\dim H^{*(t-1)}$ from below.

\subsection{Two tools}

The first tool is the argument behind the classical Singleton bound $d \le n - k + 1$ \cite{Singleton},
in the form we need.

\begin{lemma}[Singleton step]\label{lem:singleton}
Let $C \subsetneq C' \subseteq \F^n$ be linear. There is $v \in \F^n$ with $v \perp C$, $v \not\perp C'$ and
$\wt(v) \le \dim C + 1$.
\end{lemma}
\begin{proof}
Choose $h \in C' \setminus C$ and let $\Gamma$ be the matrix whose rows are a basis of $C$ followed by $h$. It
has rank $\dim C + 1$, so it has an invertible square submatrix on some set of $\dim C + 1$ columns.
Solving on these columns gives $v$ supported there with $v \perp C$ and $h \cdot v = 1$.
\end{proof}

The second tool bounds the dimension of a product from below. We say that a code $V$ is \emph{decomposable} if it
is the direct sum $V = V_1 \oplus V_2$ of two nonzero codes supported on disjoint sets of coordinates, that
is, if it has a block-diagonal generator matrix after a permutation of the coordinates. For general codes
$\dim(S * T)$ can be much larger than $\dim S + \dim T$, but it cannot be much smaller unless $S * T$ is decomposable.
For a decomposable code $V$ as above, $V * V = (V_1 * V_1) \oplus (V_2 * V_2)$, and $\dim(V*V)$ can be as
small as $2\dim V - 2$. Decompositions are detected by the \emph{multiplier algebra}\footnote{Mirandola and Z\'emor \cite{MZ} call $\St(V)$
the stabilizer of $V$; we use a different name to avoid confusion with the stabilizers of a quantum
code. We follow their use of \emph{decomposable}.}
\[
  \St(V) = \{x \in \F^n : x * V \subseteq V\},
\]
which contains $\one$ and the indicator vector of each component of a decomposition. A code $V$ of full support is \emph{indecomposable} exactly when $\St(V)$ is one-dimensional, that is,
$\St(V) = \F\one$. The following theorem
is a coding analogue of Kneser's theorem in additive combinatorics \cite{Kneser}.

\begin{lemma}[Mirandola--Z\'emor \cite{MZ}]\label{lem:mz}
\begin{enumerate}
\item For nonzero linear $S, T \subseteq \F^n$ \cite[Thm.~3.3]{MZ},
      \[ \dim(S*T) \ge \dim S + \dim T - \dim \St(S*T). \]
\item $\St(V)$ has a basis of indicator vectors of pairwise disjoint sets \cite[Lemma~2.7]{MZ}. If $V$
      has full support, these sets $J_1,\dots,J_\nu$ partition $\{1,\dots,n\}$, $V$ is the direct sum of
      its restrictions $V|_{J_i}$, and each $V|_{J_i}$ has one-dimensional multiplier algebra in
      $\F^{J_i}$ \cite[Lemma~2.10]{MZ}.
\end{enumerate}
\end{lemma}

For an indecomposable code, products therefore grow additively up to the loss of a single unit.
Iterating this gives the form we use.

\begin{lemma}[Powers of an indecomposable code]\label{lem:powers}
Let $V \subseteq \F^n$ be nonzero and $t \ge 2$. If $\St(V^{*(t-1)})$ is one-dimensional, then
\[
  \dim V^{*(t-1)} \;\ge\; (t-1)\dim V - (t-2).
\]
\end{lemma}
\begin{proof}
For $1 \le j \le t-1$, if $x * V^{*j} \subseteq V^{*j}$ then $x * V^{*(t-1)} \subseteq V^{*(t-1)}$, so
$\St(V^{*j}) \subseteq \St(V^{*(t-1)})$, and $\St(V^{*j})$ is one-dimensional too. Lemma~\ref{lem:mz}(1),
applied to $V^{*j} * V = V^{*(j+1)}$, gives $\dim V^{*(j+1)} \ge \dim V^{*j} + \dim V - 1$ for
$j = 1, \dots, t-2$. Summing these inequalities gives the claim.
\end{proof}

The lemma is sharp for Reed--Solomon codes. If $V$ is the code of polynomials of degree less than $k$,
then $V^{*(t-1)}$ is the code of polynomials of degree at most $(t-1)(k-1)$, of dimension
$(t-1)k - (t-2)$, provided this is at most $n$.

\subsection{The bound}

\begin{theorem}[Transversal Singleton bound]\label{thm:bound}
Let $(H, W_0, w)$ satisfy $(G_t)$ with $\Ktau \ge 1$ and $\dZ \ge 2$. Then
\begin{equation}\label{eq:bound}
  (t-1)\,\Ktau + t\,(\dZ - 1) \;\le\; N + t - 2 .
\end{equation}
\end{theorem}

For $t = 3$ this is $2\Ktau + 3(\dZ-1) \le N + 1$, and for families with $\Ktau/N \to R$ and
$\dZ/N \to \delta_Z$ it gives $2R + 3\delta_Z \le 1$, hence $R \le 1/2$. For $t = 2$ it reads
$\Ktau + 2(\dZ - 1) \le N$. For qubit triorthogonal codes, which have $\Ktau = K$ (Section~\ref{sec:othergates}),
it gives $N \ge 2K + 2$ whenever $\dZ \ge 2$, which sharpens the bound $N \ge 2K$ of Nezami and Haah
\cite[Lemma~7]{NezamiHaah}. The hypothesis $\dZ \ge 2$ cannot be dropped for $t \ge 3$, since the code
$H = \F^N$, $W_0 = 0$ satisfies $(G_t)$ with $\Ktau = N$ and $\dZ = 1$, and $(t-1)N > N + t - 2$ for $N \ge 2$.

\begin{proof}
We first give the argument when $H^{*(t-1)}$ is indecomposable, that is, when its multiplier algebra
is one-dimensional. Write $\rho = \dim\Rad$, so that $\dim H = \rho + \Ktau$. Since $\Ktau \ge 1$, the radical
is a proper subspace of $H$, and Lemma~\ref{lem:singleton} gives $v \perp \Rad$ with $v \not\perp H$ and
$\wt(v) \le \rho + 1$. As $W_0 \subseteq \Rad$, also $v \perp W_0$, so $\dZ - 1 \le \rho$.
By the definition of $\Rad$, the space $w * \Rad$ lies in $(H^{*(t-1)})^\perp$, and it has dimension $\rho$
because $w$ has no zero entries. With Lemma~\ref{lem:powers},
\[
  \rho \;\le\; N - \dim H^{*(t-1)} \;\le\; N - (t-1)(\rho + \Ktau) + (t-2),
\]
that is, $t\rho + (t-1)\Ktau \le N + t - 2$, and $\dZ - 1 \le \rho$ gives \eqref{eq:bound}.

In general we partition the coordinates into the blocks of Lemma~\ref{lem:mz}(2) for $H^{*(t-1)}$ and run
this argument on each block. Deleting the coordinates on which $H$ vanishes keeps $(G_t)$, $\Rad$ and
$\Ktau$, lowers $N$, and does not lower $\dZ$, because a vector that attains $\dZ$ for the shorter code extends by
zeros. So we may assume that $H$ has full support. Then $Y = H^{*(t-1)}$ has full support too, since
$h^{*(t-1)}$ is nonzero wherever $h \in H$ is.

Let $J_1,\dots,J_\nu$ be the partition of the coordinates that Lemma~\ref{lem:mz}(2) gives for $Y$, and
put $n_i = |J_i|$, $H_i = H|_{J_i}$ and $Y_i = Y|_{J_i}$. Restriction commutes with products, so
$Y_i = H_i^{*(t-1)}$, and $Y = \bigoplus_i Y_i$ with $\St(Y_i)$ one-dimensional. Let
$\Rad_i = \{x \in H_i : w|_{J_i} * x \perp Y_i\}$ be the radical of the restricted form, $\rho_i = \dim\Rad_i$
and $k_i = \dim H_i - \rho_i$. The computation of the first paragraph, on $J_i$ in place of all coordinates,
gives
\begin{equation}\label{eq:block}
  t\rho_i + (t-1)k_i \;\le\; n_i + t - 2 .
\end{equation}

Two further facts tie the blocks to $\Ktau$ and $\dZ$. First, because $Y = \bigoplus_i Y_i$, a vector
$x \in H$ lies in $\Rad$ if and only if $x|_{J_i} \in \Rad_i$ for every $i$. So the map
$H \to \bigoplus_i H_i/\Rad_i$ has kernel $\Rad$, and $\Ktau \le \sum_i k_i$. Let $I = \{i : k_i \ge 1\}$ and
$m = |I|$; then $\Ktau \le \sum_{i \in I} k_i$, and $m \ge 1$ because $\Ktau \ge 1$. Second, for $i \in I$,
Lemma~\ref{lem:singleton} applied to $\Rad_i \subsetneq H_i$ gives $v_i \in \F^{J_i}$ with $v_i \perp \Rad_i$,
$v_i \not\perp H_i$ and $\wt(v_i) \le \rho_i + 1$. Extended by zeros, $v_i$ is orthogonal to $W_0$, since
every element of $W_0 \subseteq \Rad$ restricts to an element of $\Rad_i$, and not orthogonal to $H$. So
\begin{equation}\label{eq:local}
  \dZ - 1 \;\le\; \rho_i \qquad (i \in I).
\end{equation}

Summing \eqref{eq:block} over $i \in I$ and inserting \eqref{eq:local} and $\Ktau \le \sum_{i \in I} k_i$,
\[
  t\,m\,(\dZ - 1) + (t-1)\Ktau \;\le\; \sum_{i \in I} n_i + m(t-2) \;\le\; N + m(t-2).
\]
Moving $(m-1)$ copies of $t(\dZ - 1)$ to the right-hand side gives
\[
  (t-1)\Ktau + t(\dZ-1) \;\le\; N + (t-2) - (m-1)\bigl(t(\dZ-1)-(t-2)\bigr).
\]
As $\dZ \ge 2$, the bracket is at least $2$, and \eqref{eq:bound} follows. If equality holds in
\eqref{eq:bound}, then $m = 1$ and $\sum_{i \in I} n_i = N$, so $Y$ is indecomposable and every inequality in
the first paragraph is an equality.
\end{proof}

\section{Codes meeting the bound}\label{sec:tight}

The simplest extremal codes are Reed--Solomon codes \cite{ReedSolomon} evaluated on all of $\F_q$. They
rest on two facts: products of polynomials add degrees, and for every integer $e \ge 0$,
\begin{equation}\label{eq:powersum}
  \sum_{x \in \F_q} x^e = \begin{cases} -1 & \text{if $e$ is a positive multiple of $q - 1$,}\\
  0 & \text{otherwise.}\end{cases}
\end{equation}

\begin{proposition}[Unpunctured Reed--Solomon codes]\label{prop:rs}
Let $q$ be a prime power, $t \ge 2$, and $0 \le a < b$ integers with $a + (t-1)b \le q - 2$. Evaluate
polynomials at all $q$ points of $\F_q$, and let $W_0$ and $H$ be the evaluations of the polynomials of
degree at most $a$ and at most $b$. Then $(H, W_0)$ satisfies $(G_t)$ with unit weights and has
\[
  N = q, \qquad K = b - a, \qquad \dZ = a + 2 .
\]
If $a + (t-1)b = q - 2$, then $\Ktau = K$ and \eqref{eq:bound} holds with equality.
\end{proposition}
\begin{proof}
A product of one element of $W_0$ and $t-1$ elements of $H$ has degree at most $a + (t-1)b \le q-2$, so its
entries sum to zero by \eqref{eq:powersum}, which is $(G_t)$. A nonzero polynomial of degree at most $a$
has at most $a$ roots, so $W_0$ is an MDS code of dimension $a+1$, its dual has minimum distance $a + 2$,
and $\dZ \ge a+2$. Lemma~\ref{lem:singleton} applied to $W_0 \subsetneq H$ gives $\dZ \le a+2$.

Now let $a + (t-1)b = q - 2$. Let $f = \sum_{j \le b} f_j x^j$ lie in $\Rad$, and let $a < e \le b$. Since
$q - 1 - e \le q - 2 - a = (t-1)b$, the monomial $x^{q-1-e}$ is a product of $t - 1$ elements of $H$, so
$\sum_x f(x)x^{q-1-e} = 0$. By \eqref{eq:powersum} the left-hand side is $-f_e$, because $j + q - 1 - e$
lies between $1$ and $2q - 3$ and equals $q - 1$ only for $j = e$. So $f$ has degree at most $a$, that is,
$\Rad = W_0$ and $\Ktau = K$. Finally $(t-1)(b-a) + t(a+1) = a + (t-1)b + t = N + t - 2$.
\end{proof}

For $t = 3$ this gives, for instance, $[[13,4,3]]_{13}$, $[[19,7,3]]_{19}$ and $[[19,4,5]]_{19}$, each with
$2K + 3(\dZ-1) = N+1$; Table~\ref{tab:rs} lists small instances. The logical form of these codes,
which is minus the coefficient of $x^{q-1}$ in the product of the logical polynomials, is not diagonal.
Puncturing, as in \cite{KrishnaTillich,GolowichGuruswami}, gives a diagonal logical form, and the
resulting codes are extremal too.

\begin{proposition}[Punctured Reed--Solomon codes]\label{prop:prs}
Let $t \ge 2$, and let $C \subseteq \F_q^q$ consist of the evaluations at all points of $\F_q$ of the
polynomials of degree less than $k$, where $t(k-1) = q - 2$. Let $1 \le P \le k - 1$, let $\pi$ delete
$P$ fixed coordinates, let $C_0 \subseteq C$ be the words that vanish on them, and put $H = \pi(C)$ and
$W_0 = \pi(C_0)$. Then $(H, W_0)$ satisfies $(G_t)$ with unit weights, and
\[
  N = q - P, \qquad K = \Ktau = P, \qquad \dZ = k + 1 - P ,
\]
so \eqref{eq:bound} holds with equality.
\end{proposition}
\begin{proof}
Take the deleted coordinates to be the first $P$. Since $C$ is MDS of dimension $k > P$, its words take
all values on these coordinates. So there are $h_1, \dots, h_P \in C$ such that $h_j$ agrees with the
$j$-th unit vector there, and every $c \in C$ is $\sum_{j \le P} c_jh_j + c_0$ with $c_0 \in C_0$. As $C$
has minimum distance $q - k + 1 > P$, $\pi$ is injective on $C$, so $K = \dim C - \dim C_0 = P$. A product
of $t$ words of $C$ is the evaluation of a polynomial of degree at most $t(k-1) = q - 2$, so its entries
sum to zero by \eqref{eq:powersum}, and therefore
$\tau(\pi c^{(1)}, \dots, \pi c^{(t)}) = -\sum_{i \le P} c^{(1)}_i \cdots c^{(t)}_i$. This vanishes when
$c^{(1)} \in C_0$, which is $(G_t)$, and equals $-[j_1 = \dots = j_t]$ for
$c^{(s)} = h_{j_s}$. So the $\pi(h_j)$ form a basis of $H$ modulo $W_0$ on which the logical form is
diagonal with entries $-1$, and $\Ktau = K$.

Let $v \perp W_0$ with $v \not\perp H$, and extend $v$ to $u \in \F_q^q$ by $u_i = -v\cdot\pi(h_i)$ for
$i \le P$. Then $u \cdot c = v \cdot \pi(c_0) = 0$ for every $c \in C$, so $u$ is a nonzero word of
$C^\perp$, a Reed--Solomon code of minimum distance $k + 1$, and $\wt(v) \ge k + 1 - P$. Conversely,
$(t-1)P + t(\dZ - 1) \le N + t - 2 = tk - P$ by Theorem~\ref{thm:bound}, so $\dZ \le k + 1 - P$.
\end{proof}

For $t = 3$ this gives, for instance, $[[7,1,3]]_8$ ($k = 3$, $P = 1$), a code of the same parameters as
one mentioned in \cite{Cervia}, and $[[25,7,5]]_{32}$ ($k = 11$, $P = 7$).\footnote{Cervia et al.\ also
mention a $[[25,7,\ge 6]]_{32}$ code \cite[Section~VIII]{Cervia}, without a construction. By
Theorem~\ref{thm:bound}, every code of length $25$ satisfying $(G_3)$ with $\Ktau = 7$ has $\dZ \le 5$.}

\begin{table}[t]
\centering
\small
\begin{tabular}{lp{0.86\textwidth}}
\toprule
$t$ & $[[N, K, \dZ]]_p$ with equality in \eqref{eq:bound} \\
\midrule
3 & $[[7,1,3]]_7$, $[[11,3,3]]_{11}$, $[[13,4,3]]_{13}$, $[[13,1,5]]_{13}$, $[[17,6,3]]_{17}$, $[[17,3,5]]_{17}$, $[[19,7,3]]_{19}$, $[[19,4,5]]_{19}$\\
4 & $[[5,1,2]]_5$, $[[11,3,2]]_{11}$, $[[13,1,4]]_{13}$, $[[17,5,2]]_{17}$, $[[17,1,5]]_{17}$, $[[19,3,4]]_{19}$\\
\bottomrule
\end{tabular}
\caption{The codes of Proposition~\ref{prop:rs} with equality in \eqref{eq:bound}, for $t = 3, 4$,
$a \le 3$ and prime $p \le 19$.}\label{tab:rs}
\end{table}

\begin{corollary}[Published codes]\label{cor:cervia}
\begin{enumerate}
\item The $[[8,3,2]]$ code (transversal $T$, logical $CCZ$) meets \eqref{eq:bound} for $t=3$.
\item For the codes $[[42,14,6]]_{64}$ and $[[708,284,48]]_{1024}$ of \cite[Table~3]{Cervia},
$2K + 3(d^*-1) = N+1$, where $d^*$ is the lower bound on the distance stated there. Hence $\dZ = d^*$,
and at these lengths no code satisfying $(G_3)$ with nondegenerate logical form has more logical qudits
at the same $Z$-distance, or a larger $Z$-distance with the same number of logical qudits.
\end{enumerate}
\end{corollary}
\begin{proof}
(1) By Example~\ref{ex:832}, $\Ktau = 3$, and $6 + 3 = 9 = N+1$. (2) The codes of \cite{Cervia} are obtained by puncturing a
triorthogonal space at $K$ points, so the logical form is diagonal with nonzero entries and $\Ktau = K$.
Then $28 + 15 = 43$ and $568 + 141 = 709$. Theorem~\ref{thm:bound} gives $\dZ \le d^*$, and $d^*$ is a lower
bound on $\dZ$.
\end{proof}

Table~\ref{tab:lit} shows the defect $N + 1 - 2K - 3(d^*-1)$, the amount by which a code falls short of
equality in \eqref{eq:bound}, for further published codes.

\begin{table}[t]
\centering\small
\begin{tabular}{lr}
\toprule
code & defect\\
\midrule
$[[8,3,2]]$ & $0$\\
Reed--Muller $[[15,1,3]]$ \cite{BravyiKitaev} & $8$\\
Bravyi--Haah $[[3k+8,k,2]]$ \cite{BravyiHaah} & $k + 6$\\
Campbell--Howard $[[6k+2,3k,2]]$ \cite{CampbellHoward} & $0$\\
Cervia et al.\ $[[42,14,6]]_{64}$ & $0$\\
Cervia et al.\ $[[188,52,18]]_{256}$ & $34$\\
Cervia et al.\ $[[708,284,48]]_{1024}$ & $0$\\
\bottomrule
\end{tabular}
\caption{Defect $N + 1 - 2K - 3(d^*-1)$ in \eqref{eq:bound} for published codes, with $d^*$ the
distance stated in the source. For the codes of \cite[Table~3]{Cervia} (those with $j = 0$ there), $d^*$
is a lower bound. The Campbell--Howard family, whose $k = 1$ member is $[[8,3,2]]$, turns $6k+2$ $T$
gates into $k$ $CCZ$ gates with quadratic error suppression, and we read its parameters from that
description.}\label{tab:lit}
\end{table}

\section{Codes from algebraic geometry}\label{sec:ag}

\subsection{Algebraic geometry codes}\label{sec:agbackground}

Reed--Solomon codes have length at most $q + 1$. Algebraic geometry codes \cite{Goppa} replace
polynomials on the line by functions on a curve, and so reach any length over a fixed field. We recall
the facts we need in the language of function fields \cite{Stichtenoth}; introductions are
\cite{Walker,HvLP98}, and \cite{TVN07,NiederreiterXing} treat curves with many points.

A function field $\mathcal F/\F_q$ is, informally, the field of rational functions on a smooth projective
curve over $\F_q$. Its \emph{places} play the role of points; at a \emph{rational} place $P$ (a point
with coordinates in $\F_q$) a function $f$ has a value $f(P) \in \F_q \cup \{\infty\}$, and every place
carries a valuation $v_P(f) \in \mathbb Z$, the order of vanishing of $f$. A \emph{divisor}
$G = \sum_P n_PP$ is a formal integer combination of places, of degree $\deg G = \sum_P n_P\deg P$; we write
$G \ge 0$ if all $n_P \ge 0$. A nonzero function has a divisor $(f) = \sum_P v_P(f)P$ of degree zero. The
\emph{Riemann--Roch space}
\[
  \mathcal L(G) = \{f : (f) + G \ge 0\} \cup \{0\}
\]
consists of the functions whose poles are bounded by $G$. Its dimension satisfies
$\dim\mathcal L(G) \ge \deg G + 1 - g$, with equality when $\deg G > 2g - 2$, where $g$ is the \emph{genus} of
$\mathcal F$. For $\F_q(x)$ we have $g = 0$, and $\mathcal L(k\infty)$ is the space of polynomials of degree
at most $k$. Products behave as for polynomials, with $\mathcal L(G)\mathcal L(G') \subseteq \mathcal L(G + G')$
and equality when $\deg G \ge 2g + 1$ and $\deg G' \ge 2g$ (see, e.g.,
\cite{CouvreurRandriambololona,Randriambololona}).

Let $P_1, \dots, P_n$ be distinct rational places, $D = P_1 + \dots + P_n$, and $G$ a divisor whose support
avoids the $P_i$. The \emph{algebraic geometry code}
\[
  \CL(D, G) = \{(f(P_1), \dots, f(P_n)) : f \in \mathcal L(G)\}
\]
has, for $2g - 2 < \deg G < n$, dimension $\deg G + 1 - g$ and minimum distance at least $n - \deg G$.
Its dual has minimum distance at least $\deg G - 2g + 2$ \cite[Thms.~2.2.7, 2.2.8]{Stichtenoth}.
Compared with a Reed--Solomon code, the genus enters as a loss, $k + d \ge n + 1 - g$.
Table~\ref{tab:dictionary} lines up these facts with their counterparts for Reed--Solomon codes, which
are the case of the projective line.

\begin{table}[t]
\centering\small
\begin{tabular}{@{}lll@{}}
\toprule
& Reed--Solomon (line, $g = 0$) & algebraic geometry (curve of genus $g$)\\
\midrule
points & elements of $\F_q$, so $n \le q$ & rational places $P_1, \dots, P_n$\\
functions & polynomials of degree $\le k$ & $\mathcal L(G)$: poles bounded by $G$\\
dimension & $k + 1$ & $\deg G + 1 - g$ if $\deg G > 2g - 2$\\
zeros, distance & $\le k$ zeros, so $d \ge n - k$ & $\le \deg G$ zeros, so $d \ge n - \deg G$\\
products & degrees add & $\mathcal L(G)\mathcal L(G') \subseteq \mathcal L(G + G')$\\
orthogonality & $\sum_{x \in \F_q} x^e = 0$, $e \le q - 2$ & residue theorem, \eqref{eq:residue}\\
maximal degree in $(G_t)$ & $q - 2 = N - 2$ & $N + 2g - 2$ (canonical case)\\
\bottomrule
\end{tabular}
\caption{Reed--Solomon codes as the genus-$0$ case of algebraic geometry codes.}\label{tab:dictionary}
\end{table}

Orthogonality relations come from differentials. A differential $\eta$ has a divisor $(\eta)$ of degree
$2g - 2$ (a \emph{canonical divisor}) and a residue at each place, and by the \emph{residue theorem} its
residues sum to zero. If $\eta$ has a simple pole with residue $w_i$ at each $P_i$ and
$(\eta) \ge G' - D$, then for $f \in \mathcal L(G')$ the differential $f\eta$ has poles only at the $P_i$,
with residues $w_if(P_i)$, so
\begin{equation}\label{eq:residue}
  \sum_{i=1}^n w_i\,f(P_i) = 0 \quad\text{for all } f \in \mathcal L(G'), \qquad\text{that is,}\quad
  w \in \CL(D, G')^\perp.
\end{equation}
For $\F_q(x)$, $D$ the affine points and $\eta = dx/(x^q - x)$, all residues are $-1$ and
\eqref{eq:residue} is \eqref{eq:powersum}.

Long codes over a fixed field need curves with many rational places compared with their genus. By the
Drinfeld--Vl\u{a}du\c{t} bound \cite{DV}, $\limsup n/g \le \sqrt q - 1$ along families of curves. For
square $q$ this is attained, by modular and Shimura curves \cite{Ihara,TVZ} and by explicit towers of
function fields \cite{GS96}, and codes on them satisfy
$R + \delta \ge 1 - 1/(\sqrt q - 1)$, the TVZ bound \cite{TVZ}.

\subsection{The two-divisor construction}

To build codes satisfying $(G_t)$ from a curve, take $W_0$ and $H$ from two nested Riemann--Roch spaces
$\mathcal L(G_0) \subseteq \mathcal L(G_1)$. A product of one element of $W_0$ and $t - 1$ elements of $H$
then lies in $\mathcal L(G_0 + (t-1)G_1)$, and by \eqref{eq:residue} it sums to zero against the
residues of a suitable differential.

\begin{theorem}[Two-divisor construction]\label{thm:ag}
Let $t \ge 2$ and let $G_0 \le G_1$ be divisors with support disjoint from $D$, of degrees
$a = \deg G_0 > 2g-2$ and $b = \deg G_1$. Let $w$ be a nonzero element of
$\CL(D, G_0 + (t-1)G_1)^\perp$, put $N = \wt(w)$ and $D_w = \sum_{i \in \supp w} P_i$. Then
\[
   W_0 = \CL(D_w, G_0) \;\subseteq\; H = \CL(D_w, G_1), \qquad \text{with weights } w|_{\supp w},
\]
satisfies $(G_t)$, and
\[
  N \ge a + (t-1)b - 2g + 2, \qquad K = b - a, \qquad \dZ \ge a - 2g + 2 .
\]
A nonzero $w$ exists whenever $a + (t-1)b \le n + g - 2$. If moreover $a + (t-1)b = N + 2g - 2$ and
$b \ge 2g+1$, then $\Ktau = K$ and
\begin{equation}\label{eq:gapt}
  (t-1)K + t(\dZ - 1) \;\ge\; N + t - 2 - 2(t-1)g ,
\end{equation}
which for $t = 3$ reads $2K + 3(\dZ - 1) \ge N + 1 - 4g$.
\end{theorem}
\begin{proof}
For $f_1 \in \mathcal L(G_0)$ and $f_2,\dots,f_t \in \mathcal L(G_1)$ the product lies in
$\mathcal L(G_0 + (t-1)G_1)$, so $\sum_i w_i (f_1 \cdots f_t)(P_i) = 0$; as $w$ vanishes outside its support,
this is $(G_t)$. Since $w$ is a nonzero word of $\CL(D, G_0+(t-1)G_1)^\perp$, we have
$N \ge a + (t-1)b - 2g + 2 > b$, using $a > 2g - 2$. So evaluation on $D_w$ is injective on
$\mathcal L(G_1)$, and since $b \ge a > 2g - 2$, the Riemann--Roch theorem gives
$K = \dim\mathcal L(G_1) - \dim\mathcal L(G_0) = b - a$. A vector
orthogonal to $W_0$ lies in $\CL(D_w,G_0)^\perp$, whose minimum distance is at least $a - 2g + 2$. For
existence, $\dim \CL(D,G_0+(t-1)G_1) \le a + (t-1)b + 1 - g < n$.

Now assume $a + (t-1)b = N + 2g - 2$ and $b \ge 2g+1$. Then
$\mathcal L(G_1)\mathcal L(jG_1) = \mathcal L((j+1)G_1)$ for $j \ge 1$, so
$\mathcal L(G_1)^{t-1} = \mathcal L((t-1)G_1)$, and $(t-1)b < N$ because $a > 2g-2$. Hence
$H^{*(t-1)} = \CL(D_w, (t-1)G_1)$ has dimension $(t-1)b + 1 - g$. Since $w|_{\supp w} * \Rad \perp H^{*(t-1)}$
and $w|_{\supp w}$ has no zero entry, $\dim \Rad \le N - (t-1)b - 1 + g = a + 1 - g = \dim W_0$, so
$\Rad = W_0$. Finally $(t-1)(b-a) + t(a - 2g + 1) = a + (t-1)b - 2tg + t = N + t - 2 - 2(t-1)g$.
\end{proof}

We call the case $a + (t-1)b = N + 2g - 2$ \emph{canonical}. The products then have the largest degree
compatible with $(G_t)$. Compared with the line, the genus costs $2(t-1)g$ in \eqref{eq:gapt}. The
largest degree is $N + 2g - 2$ instead of $N - 2$, a gain of $2g$, but the guaranteed $\dZ$ is smaller
by $2g$ and counts $t$ times, while $K = b - a$ does not involve $g$. At $g = 0$, evaluating at all points
of $\F_q$ with $G_0, G_1$ multiples of the place at infinity and $w = \one$, the theorem is
Proposition~\ref{prop:rs}. In general $w$ is the vector of residues of a differential
$\eta$ with $(\eta) \ge G_0 + (t-1)G_1 - D$, and the condition $a + (t-1)b = N + 2g - 2$ says that
$G_0 + (t-1)G_1 - D_w$ is canonical. Once bases of the Riemann--Roch spaces are known the construction is
linear algebra, since $w$ is a null vector of an evaluation matrix. The punctured codes of \cite{Cervia} are
the case $t = 3$, $G_0 = G - (\text{punctured points})$, $G_1 = G$, with those points removed from $D$.

The canonical condition is what makes the logical form nondegenerate. In general, if $b \ge 2g + 1$
and $(t-1)b < N$, the argument of the proof gives
$K - \Ktau \le N + 2g - 2 - (a + (t-1)b)$, so each unit by which $a + (t-1)b$ falls short of
$N + 2g - 2$ can cost one logical qudit. It does in small one-point examples on elliptic and genus-$2$
curves with $a + 2b = N + 2g - 3$ ($t = 3$), where we found $\Ktau = K - 1$. Table~\ref{tab:ag} lists
one-point codes in the canonical case. Their defect in \eqref{eq:bound} is $4g$, so \eqref{eq:gapt} is
attained.

\begin{table}[t]
\centering
\begin{tabular}{llccc}
\toprule
curve over $\F_p$ & $g$ & $(a,b)$ & $[[N,K,\dZ]]$ & defect in \eqref{eq:bound}\\
\midrule
$y^2 = x^3 + 3$, $p=7$ & 1 & $(2,5)$ & $[[12,3,2]]$ & $4$\\
$y^2 = x^3 + 1$, $p=13$ & 1 & $(3,4)$ & $[[11,1,3]]$ & $4$\\
$y^2 = x^5 + x + 2$, $p=13$ & 2 & $(4,7)$ & $[[16,3,2]]$ & $8$\\
\bottomrule
\end{tabular}
\caption{One-point codes $G_0 = aO$, $G_1 = bO$, with $O$ the point at infinity, in the canonical case
$a + 2b = N + 2g - 2$ for $t = 3$. The weights, $\Ktau = K$ and the exact $\dZ$ were computed
directly.}\label{tab:ag}
\end{table}

\subsection{The Garcia--Stichtenoth tower}\label{sec:tower}

For an asymptotically good family, Theorem~\ref{thm:ag} needs three things from a sequence of curves:
\begin{enumerate}
\item many rational places compared with the genus, with $n/g$ close to the optimum $\sqrt q - 1$;
\item a differential with a simple pole and residue $1$ at every evaluation place, so that the weights
are all $1$;
\item zeros of that differential supported on places of small total degree, so that divisors
$G_0 + (t-1)G_1$ of degree close to $n + 2g - 2$ satisfy the hypothesis of \eqref{eq:residue}.
\end{enumerate}
The Garcia--Stichtenoth tower provides all three. Let $\ell$ be a power of a prime $p$ and $q = \ell^2$.
The tower \cite{GS96} is $\mathcal F_0 \subseteq \mathcal F_1 \subseteq \cdots$ with
$\mathcal F_0 = \F_q(x_0)$ and $\mathcal F_{i+1} = \mathcal F_i(x_{i+1})$,
\begin{equation}\label{eq:gs}
  x_{i+1}^\ell + x_{i+1} = \frac{x_i^\ell}{x_i^{\ell-1} + 1}.
\end{equation}
Following Stichtenoth \cite{StichtenothTransitive}, put
\[
  \xi = x_0^\ell + x_0, \qquad z = \xi^{\ell-1}, \qquad \mathcal E_0 = \F_q(z) \subseteq \F_q(\xi) \subseteq \mathcal F_0,
\]
and for $i \ge 1$ let $\mathcal E_i$ be the Galois closure of $\mathcal F_{i-1}/\mathcal E_0$.\footnote{We
use the Galois closure because all places of $\mathcal E_i$ above a given place of $\mathcal E_0$ then
have the same ramification index.} In $\mathcal E_i$ let $D_i$, $A_i$ and $B_i$ be the sums of the places
above $z = 1$, $\xi = 0$ and $\xi = \infty$, and let $n_i = [\mathcal E_i : \mathcal E_0]$.

The places of $D_i$ are the evaluation points. The place $z = 1$ of $\mathcal E_0$ \emph{splits
completely}, that is, it has $n_i = [\mathcal E_i : \mathcal E_0]$ rational places above it, the most
possible, so $n$ grows as fast as possible. All the
ramification, which makes the genus grow, lies above $\xi = 0$ and $\xi = \infty$, that is, in $A_i$ and
$B_i$, and the Hurwitz genus formula then gives $g \approx n/(\ell - 1)$. The differential $dz/(z-1)$ has
its poles at the evaluation places and its zeros in $A_i$ and $B_i$.

\begin{proposition}[Stichtenoth]\label{prop:tower}
Let $\ell$ be any prime power, $q = \ell^2$ and $i \ge 1$. Then $\F_q$ is the full constant field of
$\mathcal E_i$;\footnote{That is, $\mathcal E_i$ is the function field of a curve over $\F_q$ that remains
irreducible over every extension of $\F_q$.} $D_i$ consists of $n_i$ rational places; $A_i$ and $B_i$ have
support disjoint from $D_i$; and there are powers $\alpha_i, \beta_i$ of $p$ with $\alpha_i \ge \ell^{i-1}$,
$\beta_i \ge \ell^i$ such that, with $g_i$ the genus of $\mathcal E_i$,
\begin{gather}
  \alpha_i \deg A_i = \beta_i \deg B_i = \frac{n_i}{\ell - 1}, \qquad
  g_i = 1 + \frac{n_i}{\ell-1}\Bigl(1 - \frac1{\alpha_i} - \frac1{\beta_i}\Bigr), \label{eq:tower1}\\
  \Delta_i := (\ell\alpha_i - 2)A_i + (\beta_i - 2)B_i = D_i + (\eta_i), \qquad \eta_i = \frac{dz}{z-1},
  \label{eq:tower2}
\end{gather}
and $\eta_i$ has a simple pole with residue $1$ at every place of $D_i$. At the first level
$\mathcal E_1 = \F_q(x_0)$, $\alpha_1 = 1$ and $\beta_1 = \ell$.
\end{proposition}

Here $\alpha_i$ and $\beta_i$ are the ramification indices of the places of $A_i$ and $B_i$ over
$\F_q(\xi)$, so that $(\xi) = \alpha_iA_i - \beta_iB_i$. The proposition gives the three requirements. First,
$g_i/n_i \to 1/(\ell - 1)$. Second, by \eqref{eq:residue}, the all-ones vector is orthogonal to
$\CL(D_i, G)$ for every $G \le \Delta_i$. Third, $\deg\Delta_i = n_i + 2g_i - 2$ with
$\deg A_i + \deg B_i = o(n_i)$.

The proposition is due to Stichtenoth \cite{StichtenothTransitive}; for $\ell = 2^r$ it is the statement
used by San-Jos\'e \cite{SanJose}. Appendix~\ref{app:tower} shows how the proposition follows from
\cite[Thm.~1.7]{StichtenothTransitive}, which holds for every square $q$, and derives the divisor
identity \eqref{eq:tower2}, which in the literature is stated only in characteristic $2$.

\begin{example}[Level $1$]\label{ex:level1}
At the first level the curve is the projective line, and the evaluation points, the divisors and the
Riemann--Roch spaces are explicit. We have $D_1 = \{x_0 = c : c \in \F_q,\ c^\ell + c \ne 0\}$,
$n_1 = \ell^2 - \ell$. For instance, for $\ell = 7$ write $\F_{49} = \F_7(i)$ with $i^2 = -1$; since
$(\alpha + \beta i)^7 = \alpha - \beta i$, the places of $D_1$ are the $42$ elements $\alpha + \beta i$ with
$\alpha \ne 0$. The evaluation points at higher levels are the places of $D_i$ above them. Moreover
$g_1 = 0$, $\Delta_1 = (\ell-2)(A_1 + B_1)$, and
$\mathcal L(c(A_1 + B_1)) = \{f(x_0)/\xi^c : \deg f \le c(\ell+1)\}$. For $t = 3$ and $0 \le c_0 < c_1$, with
$c_0 + 2c_1 = \ell-2$, the divisors $G_j = c_j(A_1+B_1)$ and unit weights give by Theorem~\ref{thm:ag}
generalized Reed--Solomon codes (Reed--Solomon codes with each coordinate multiplied by a fixed nonzero
scalar) with $N = \ell^2-\ell$, $K = \Ktau = (c_1 - c_0)(\ell+1)$ and
$\dZ = c_0(\ell+1) + 2$. They meet \eqref{eq:bound} with equality, since the lower bound on $\dZ$ from
Theorem~\ref{thm:ag} and the upper bound from Theorem~\ref{thm:bound} coincide. Examples are
$[[42, 8, 10]]_{49}$, $[[72, 20, 12]]_{81}$, $[[110, 36, 14]]_{121}$ and $[[56, 27, 2]]_{64}$.
\end{example}

\begin{theorem}\label{thm:tower}
Let $t \ge 2$, let $\ell > 2t - 1$ be a prime power, $q = \ell^2$, and let $\lambda$ be real with
$2/(\ell+1) < \lambda < 1/t$. There is a sequence of codes over $\F_q$ satisfying $(G_t)$ with unit
weights, of lengths $N_i = n_i \to \infty$, such that
\[
  \frac{K_i}{N_i} \to \frac{(1-t\lambda)(\ell+1)}{(t-1)(\ell-1)}, \qquad
  \liminf \frac{d_{Z,i}}{N_i} \ge \frac{\lambda(\ell+1) - 2}{\ell - 1},
\]
and $K_{\tau,i}/K_i \to 1$. In particular the limiting rate $R$ and relative $Z$-distance
$\delta_Z$ satisfy
\begin{equation}\label{eq:tvzt}
  (t-1)R + t\delta_Z \;\ge\; 1 - \frac{2(t-1)}{\ell - 1},
\end{equation}
which for $t = 3$ and every prime power $\ell \ge 7$ reads
\begin{equation}\label{eq:tvz}
  2R + 3\delta_Z \;\ge\; 1 - \frac{4}{\ell - 1}.
\end{equation}
\end{theorem}

A larger $\lambda$ means a larger $Z$-distance and a smaller rate.

\begin{proof}
The parameter $\lambda$ divides the degree of $\Delta_i$ between stabilizers and
logicals, giving $G_0$ a fraction $\lambda$ of it and $G_1$ a fraction $(1-\lambda)/(t-1)$, so that
$G_0 + (t-1)G_1 \le \Delta_i$ with degree close to $\deg \Delta_i$. Precisely, write $\kappa_A = \ell\alpha_i - 2$, $\kappa_B = \beta_i - 2$ and, for $\star \in \{A,B\}$,
$c_0^\star = \lfloor \lambda \kappa_\star\rfloor$ and $c_1^\star = \lfloor (1-\lambda)\kappa_\star/(t-1) \rfloor$.
Since $\lambda < 1/t$ we have $\lambda < (1-\lambda)/(t-1)$, so $c_0^\star \le c_1^\star$, and
$c_0^\star + (t-1)c_1^\star \le \kappa_\star$. Put $G_j = c_j^A A_i + c_j^B B_i$ for $j = 0,1$. Then
$G_0 \le G_1$ and $G_0 + (t-1)G_1 \le \Delta_i$, so by \eqref{eq:tower2} and \eqref{eq:residue} the
all-ones vector lies in $\CL(D_i, G_0+(t-1)G_1)^\perp$. We apply Theorem~\ref{thm:ag} with $w = \one$
and $N = n_i$.

By \eqref{eq:tower1}, $\deg A_i + \deg B_i = o(n_i)$, $g_i/n_i \to 1/(\ell-1)$ and
$\deg \Delta_i = n_i + 2g_i - 2$, so $\deg \Delta_i/n_i \to (\ell+1)/(\ell-1)$. Since $\deg\Delta_i = \kappa_A\deg A_i + \kappa_B\deg B_i$ and each floor loses less than one,
$a = \lambda \deg \Delta_i - o(n_i)$ and $b = (1-\lambda)\deg \Delta_i/(t-1) - o(n_i)$, whence
\[
  \frac{a}{n_i} \to \frac{\lambda(\ell+1)}{\ell-1}, \qquad
  \frac{b}{n_i} \to \frac{(1-\lambda)(\ell+1)}{(t-1)(\ell-1)}, \qquad \frac{2g_i}{n_i} \to \frac{2}{\ell-1}.
\]

Comparing these limits, four conditions hold for large $i$.
\begin{enumerate}
\item[(a)] $a > 2g_i - 2$, as Theorem~\ref{thm:ag} requires, because $\lambda(\ell+1) > 2$.
\item[(b)] $(t-1)b < n_i$, because $(1-\lambda)(\ell+1) < \ell - 1$, again as $\lambda > 2/(\ell+1)$.
\item[(c)] $b \ge 2g_i + 1$. Since $\lambda < 1/t$, $\lim b/n_i > (\ell+1)/(t(\ell-1))$, and this exceeds
$2/(\ell-1)$ because $\ell > 2t-1$.
\item[(d)] $\deg \Delta_i - (a + (t-1)b) < t(\deg A_i + \deg B_i) = o(n_i)$, since
$\kappa_\star - c_0^\star - (t-1)c_1^\star < t$ for $\star \in \{A, B\}$. So the codes are close to the
canonical case.
\end{enumerate}

By Theorem~\ref{thm:ag} and (a), the two limits in the statement are those of
$(b-a)/n_i$ and $(a - 2g_i)/n_i$. For $\Ktau$ we argue as in the proof of
Theorem~\ref{thm:ag}. By (b) and (c), $H^{*(t-1)} = \CL(D_i, (t-1)G_1)$ has dimension $(t-1)b + 1 - g_i$,
so $\dim\Rad \le n_i - (t-1)b - 1 + g_i$, while $\dim W_0 = a + 1 - g_i$ by (a). Hence
$\dim\Rad - \dim W_0 \le \deg \Delta_i - (a + (t-1)b) = o(n_i)$ by (d), and $K_{\tau,i} = K_i - o(n_i)$.
Finally
$(t-1)R + t\delta_Z \ge \frac{(1-t\lambda)(\ell+1)}{\ell-1} + \frac{t\lambda(\ell+1) - 2t}{\ell-1}
 = \frac{\ell + 1 - 2t}{\ell-1}$. The characteristic enters only through Proposition~\ref{prop:tower}, which holds in every characteristic.
\end{proof}

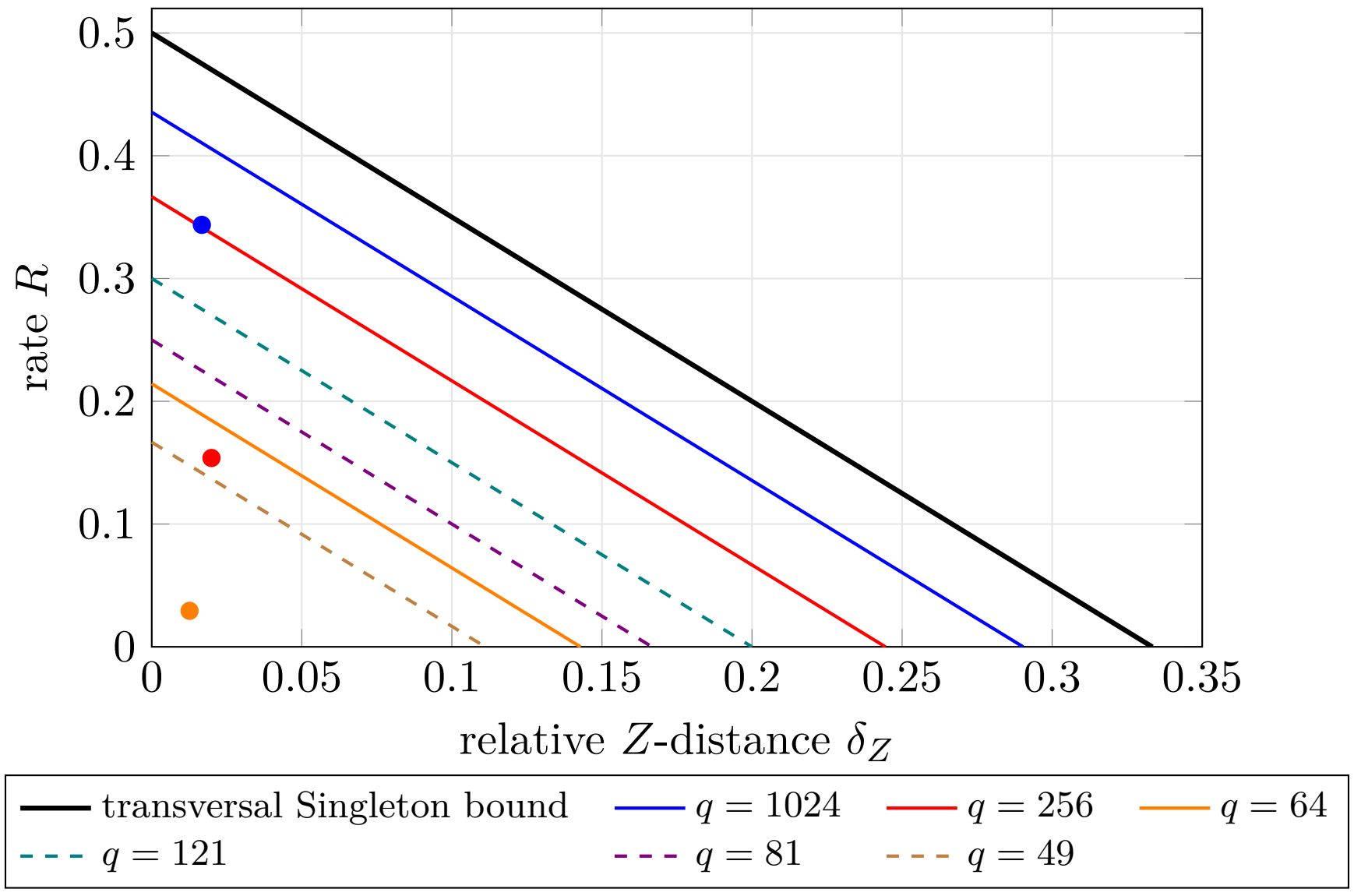
\begin{figure}[t]
\centering
\begin{tikzpicture}
\begin{axis}[width=10.5cm,height=7cm,xlabel={relative $Z$-distance $\delta_Z$},ylabel={rate $R$},
  xmin=0,xmax=0.35,ymin=0,ymax=0.52,legend style={font=\footnotesize,at={(0.5,-0.2)},anchor=north,/tikz/every even column/.append style={column sep=0.3cm}},legend cell align=left,legend columns=4,
  grid=both,grid style={gray!20},
  scaled x ticks=false,xticklabel style={/pgf/number format/fixed,/pgf/number format/precision=2}]
\addplot[black,very thick,domain=0:0.3334,samples=2]{(1-3*x)/2};
\addlegendentry{transversal Singleton bound}
\addplot[blue,thick,domain=0:0.2903,samples=2]{(27/31-3*x)/2};
\addlegendentry{$q=1024$}
\addplot[red,thick,domain=0:0.2445,samples=2]{(11/15-3*x)/2};
\addlegendentry{$q=256$}
\addplot[orange,thick,domain=0:0.1429,samples=2]{(3/7-3*x)/2};
\addlegendentry{$q=64$}
\addplot[teal,thick,dashed,domain=0:0.2,samples=2]{(3/5-3*x)/2};
\addlegendentry{$q=121$}
\addplot[violet,thick,dashed,domain=0:0.1667,samples=2]{(1/2-3*x)/2};
\addlegendentry{$q=81$}
\addplot[brown,thick,dashed,domain=0:0.1111,samples=2]{(1/3-3*x)/2};
\addlegendentry{$q=49$}
\addplot[only marks,mark=*,blue] coordinates {(0.0167,0.3437)};
\addplot[only marks,mark=*,red] coordinates {(0.0199,0.1538)};
\addplot[only marks,mark=*,orange] coordinates {(0.0126,0.0293)};
\end{axis}
\end{tikzpicture}
\caption{The transversal Singleton bound $2R + 3\delta_Z \le 1$ (Theorem~\ref{thm:bound}) and the achievable lines
$2R + 3\delta_Z = 1 - 4/(\ell-1)$ of Theorem~\ref{thm:tower} (solid for characteristic $2$, dashed for odd
characteristic). Dots show the codes of \cite{Cervia} with $j = 4$ for the same $q$, plotted at $K/N$ and
$d^*/N$; since $d^*$ is a lower bound, the true points may lie further right.}\label{fig:lines}
\end{figure}

For $t = 3$ the line is $2R + 3\delta_Z = (\ell-5)/(\ell-1)$, and as $\lambda$ runs over
$(2/(\ell+1), 1/3)$ the limiting pair $(R, \delta_Z)$ moves along it between
$\bigl(\tfrac{\ell-5}{2(\ell-1)}, 0\bigr)$ and $\bigl(0, \tfrac{\ell-5}{3(\ell-1)}\bigr)$, endpoints
excluded; Figure~\ref{fig:lines} compares these lines with the transversal Singleton bound. By
Proposition~\ref{prop:gates}, for $p > t$ the single-block gate $U_{t,\one}$ acts on these codes, for
instance the cubic phase gate on the codes over $\F_{49}$.

\section{Discussion}\label{sec:conclusion}

For $t = 3$ and a fixed alphabet $\F_{\ell^2}$ with $\ell \ge 7$, the best achievable pairs
$(R, \delta_Z)$ lie between the transversal Singleton bound $2R + 3\delta_Z \le 1$ and the line
\eqref{eq:tvz}, and we do not know where. Smaller alphabets are not covered by Theorem~\ref{thm:tower}.
Its route needs curves with $n/g > 4$, which by the Drinfeld--Vl\u{a}du\c{t} bound exist only for
$q > 25$. Over $\F_{32}$ the tower of Bassa,
Beelen, Garcia and Stichtenoth reaches $n/g \to 4.2$ \cite{BBGS}, and we do not know whether it carries a
differential of the required shape. Over $\F_{27}$ the best known ratio is $3.2$ \cite{BBGS}.

Every code we know that meets \eqref{eq:bound} with $\dZ \ge 3$ has $N \le q$, and we do not know whether
every such code is of Reed--Solomon type. For $t = 3$, equality forces $\dim(H*H) = 2\dim H - 1 \le N - 2$. If $H$ is MDS, the Vosper-type
theorem \cite[Thm.~4.2]{MZ}, which classifies MDS codes whose product has this smallest possible
dimension, makes $H$ a generalized Reed--Solomon code, so $N \le q + 1$. We do not know whether equality
forces $H$ to be MDS. A positive answer would give $2\Ktau + 3(\dZ - 1) \le N$ whenever $N > q + 1$ and
$\dZ \ge 3$.

For qubits we use only the mod-$2$ condition; the mod-$4$ and mod-$8$
conditions for an exact transversal $T$ may strengthen the bound. A joint bound on $\Ktau$, $\dZ$ and $\dX$ is
open. The logical gate of our codes is a nondegenerate form of degree $t$, not a product of
standard gates on separate qudits; it would be interesting to determine how many standard gates Clifford operations can extract from it. Finally, the constructions of Section~\ref{sec:ag} are related
to those of arithmetic secret sharing and multiparty computation, which also rest on componentwise
products of algebraic geometry codes on towers \cite{CCCX09,CCXY18}.

\section*{Acknowledgements}

The author thanks Prof.\ Prem Saran Satsangi for inspiration and guidance. The author also thanks
T.\ Saha for sharing unpublished notes on qudit CSS-T codes, which independently obtain the cubic
conditions without self-orthogonality for transversal non-Clifford gates for $p\ge5$. This work was supported by
DST-SERB grant (CRG/\allowbreak 2021/\allowbreak 009137).

The author acknowledges the assistance of large language models (Anthropic Claude Fable 5.2 and
Opus 5.5) and takes full responsibility for the content of this paper.

\appendix

\section{Proof of Proposition~\ref{prop:gates}}\label{app:gates}

We use the expansion \eqref{eq:Fexpand} of $F(c + a) - F(c)$.

(i) For $a \in W_0$, $c \in H$ and $k \ge 1$, the $k$-th term of \eqref{eq:Fexpand} is the inner product of $w * a$ with
$a^{*(k-1)} * c^{*(t-k)} \in H^{*(t-1)}$, which vanishes by $(G_t)$. Hence $F(c + a) = F(c)$, and
$U_{t,w}$ multiplies every term of $|c + W_0\rangle$ by the same phase.

(ii) The operator $Z(z)U_{t,w}$ multiplies $|c\rangle$ by $\omega^{\Tr(F(c) + z\cdot c)}$. Code states of
different cosets have disjoint supports, so a diagonal operator that preserves the code space maps each
$|c + W_0\rangle$ to a multiple of itself, and its phase is constant on $c + W_0$. That is,
$\Tr(F(c+a) - F(c) + z\cdot a) = 0$ for $c \in H$ and $a \in W_0$. Replace $c$ by $\mu c$ with
$\mu \in \F_q$. By \eqref{eq:Fexpand} the left-hand side is $\sum_{e=0}^{t-1}\Tr(\beta_e\mu^e)$ with
$\beta_{t-1} = t\sum_l w_lc_l^{t-1}a_l$. As a function of $\mu$,
$\Tr(\beta\mu^e) = \sum_{i<r}\beta^{p^i}\mu^{ep^i}$, and the exponents $ep^i$ with $1 \le e \le t-1 < p$,
$0 \le i < r$, are distinct and smaller than $q$. A polynomial of degree less than $q$ that vanishes on
$\F_q$ is zero, so $\beta_{t-1} = 0$. Since $t$ is invertible, $\sum_l w_l c_l^{t-1}a_l = 0$ for all
$c \in H$, $a \in W_0$, and since $(t-1)!$ is invertible, polarization gives $(G_t)$.

(iii) We have $\bar F(x) = \bar\tau(x,\dots,x)$ for the symmetric $t$-linear form $\bar\tau$ on $H/W_0$.
For $y \in R$, every term of the expansion \eqref{eq:Fexpand} of $\bar F(s + y) - \bar F(s)$ contains $y$ as
an argument of $\bar\tau$ and vanishes. So $\bar F(y + s) = \bar F(s)$ for $y \in R$ and $s \in S$, and the
logical gate is the identity on $R$ times a diagonal gate $D_S$ on $S$.

A diagonal gate $\omega^{\Tr P}$, with $P$ a polynomial of degree at most $k$, lies in the $k$-th level of
the hierarchy. For $k = 1$, $\Tr P$ is $\F_p$-affine and the gate is a Pauli operator. For $k \ge 2$ it
commutes with $Z$-type Pauli operators and conjugates $X(s)$ to $X(s)\,\omega^{\Tr(P(x+s) - P(x))}$, whose
phase has degree at most $k - 1$. As $\deg \bar F \le t$, $D_S$ lies in the $t$-th level.

Now let $t = 3$ and $s \in S$ be nonzero. Conjugation gives
\[
  D_S\bar X(s)D_S^\dagger = \bar X(s)\,\omega^{\Tr \partial_s\bar F}, \qquad
  \partial_s\bar F(x) = \bar F(x + s) - \bar F(x) .
\]
If this were a Pauli operator, $\Tr\partial_s\bar F$ would be $\F_p$-affine on $S$, so its second
differences $\Tr(6\bar\tau(s,u,v))$ would vanish for all $u, v \in S$. Replacing $u$ by $\mu u$ with
$\mu \in \F_q$ would give $\bar\tau(s,u,v) = 0$ for all $u, v \in S$, and hence, as $\bar\tau$ vanishes when
an argument lies in $R$, $s \in R$, a contradiction. In particular, the logical gate is not a Clifford
operator if $\Ktau \ge 1$, and it is the identity if $\Ktau = 0$. \qed

\section{Proof of Proposition~\ref{prop:tower}}\label{app:tower}

Apart from the divisor identity \eqref{eq:tower2}, every statement of Proposition~\ref{prop:tower} is
contained in \cite[Thm.~1.7]{StichtenothTransitive}, which is stated for every square $q = \ell^2$ and every
characteristic.\footnote{We use the item labels of the arXiv version (arXiv:math/0506264v1); in the
journal version the items are numbered 1)--9).} In the notation of \cite{StichtenothTransitive}, our $\xi$ is
$w = x_0^\ell + x_0$, and our $\mathcal E_i$ is the field $E_n$ with $n = i$.

By item (a), $\F_q$ is the full constant field of $\mathcal E_i$. By item (e), the
place $(z = 1)$ splits completely in $\mathcal E_i/\mathcal E_0$ into rational places, so $D_i$ consists
of $n_i$ rational places. By item (f),
$(\xi) = \alpha_iA_i - \beta_iB_i$, where $\alpha_i$ and $\beta_i$, the ramification indices of
$\mathcal E_i/\F_q(\xi)$ above $(\xi = 0)$ and $(\xi = \infty)$, are powers of $p$ with $\alpha_i \ge \ell^{i-1}$
and $\beta_i \ge \ell^i$. Taking degrees gives
$\alpha_i\deg A_i = \beta_i\deg B_i = [\mathcal E_i : \F_q(\xi)] = n_i/(\ell-1)$. The supports of $A_i$,
$B_i$ and $D_i$ lie above the distinct places $z = 0$, $z = \infty$ and $z = 1$ of $\mathcal E_0$, so they
are disjoint. By item (g), the different of $\mathcal E_i/\F_q(\xi)$ is
$2(\alpha_i - 1)A_i + 2(\beta_i - 1)B_i$, and the Hurwitz genus formula then gives
$2g_i - 2 = -2n_i/(\ell-1) + 2(\alpha_i-1)\deg A_i + 2(\beta_i-1)\deg B_i$, which is the genus in
\eqref{eq:tower1}; this is item (h).

It remains to prove the divisor identity \eqref{eq:tower2}. In the proof of \cite[Prop.~4.4]{StichtenothTransitive}, the divisor of
the differential $d\xi/(1-z)$ is computed; its residues at the places of $D_i$ are the values of $\xi$
rather than $1$. For $q$ even, an identity of the same form appears as \cite[Eq.~(8.17)]{Stichtenoth}, in a
proof that assumes characteristic $2$. We derive it in every characteristic. The divisor of
$d\xi$ in $\F_q(\xi)$ is $-2(\xi=\infty)$, so by item (g), in $\mathcal E_i$,
\[
  (d\xi) = -2\beta_iB_i + 2(\alpha_i - 1)A_i + 2(\beta_i-1)B_i = (2\alpha_i - 2)A_i - 2B_i .
\]
Now $dz = (\ell-1)\xi^{\ell-2}d\xi = -\xi^{\ell-2}d\xi$, because $\ell = 0$ in $\F_q$. This is the only
place where the characteristic enters, and $\ell - 1 = -1$ is a unit for every $p$. Hence
\[
  (dz) = (\ell-2)(\alpha_iA_i - \beta_iB_i) + (2\alpha_i-2)A_i - 2B_i
       = (\ell\alpha_i - 2)A_i - \bigl((\ell-2)\beta_i + 2\bigr)B_i .
\]
The function $z - 1$ has a simple zero at each place of $D_i$, because $(z=1)$ is unramified, and its
pole divisor is that of $\xi^{\ell-1}$, so $(z-1) = D_i - (\ell-1)\beta_iB_i$. Subtracting,
\[
  \Bigl(\frac{dz}{z-1}\Bigr) = (\ell\alpha_i - 2)A_i + (\beta_i - 2)B_i - D_i .
\]
At a place of $D_i$ the function $\pi = z - 1$ is a local parameter, so $\eta_i = d\pi/\pi$ has a simple
pole with residue $1$.

At the first level, the extension $\mathcal F_0/\mathcal E_0$ is Galois with group
$x_0 \mapsto cx_0 + b$, $c \in \F_\ell^\times$, $b^\ell + b = 0$, of order $\ell(\ell-1)$. So
$\mathcal E_1 = \mathcal F_0$, the place $(\xi=0)$ is unramified and $(\xi = \infty)$ is totally ramified
in $\mathcal F_0/\F_q(\xi)$, and $\alpha_1 = 1$, $\beta_1 = \ell$.

\bibliographystyle{quantum}
\bibliography{refs-singleton}

\end{document}